# Opening a New Frontier for the Periodic Table: A Modern-Day Alchemy Overlooked for Half a Century - Double Glow Plasma Surface Metallurgy Technology

Zhong Xu
Taiyuan University of Technology, China

**Abstract**

For over a century, plasma surface alloying has been constrained by a fundamental bottleneck: the vast majority of metallic elements could not undergo surface alloying reactions, substantially hindering advances in surface physics and chemistry of materials.

The author discovered the 'double glow discharge phenomenon' in 1978 and subsequently invented 'double glow plasma surface metallurgy technology' (Xu-Tec Process) in 1980. Based on coupled double glow discharge and ion bombardment induced vacancy diffusion, the technique yields novel gradient surface alloys with metallurgical bonding via sputtering, transport, deposition, diffusion, and chemical interactions between alloying and substrate elements.

It enables the utilization of most alloying elements in the periodic table and their multi-component combinations to produce surface alloys featuring high hardness, wear resistance, corrosion resistance, and high-temperature oxidation resistance on steels, titanium and its alloys, inter-metallic compounds, and other substrates. By integrating vacuum technology, gas discharge, plasma, and surface physics and chemistry, a new model for manufacturing new materials has been established: low-end materials + surface alloying = high-end materials, thereby pioneering a new discipline:'plasma surface metallurgy'.

Characterized by freedom from corrosion and contamination, the technology saves substantial alloying resources. It represents an environmentally benign, resource-efficient strategy and provides a new pathway for preserving precious metallic resources for humankind.

This paper introduces the fundamental mechanisms of material surfaces, glow discharge, and low-temperature plasma, outlines the Xu-Tec process, and highlights experimental findings, application cases, and future prospects.

## 1 Importance of Material Surfaces

The surface of a material is the interface where a solid material meets its external environment (gas, liquid, vacuum, other solids, etc.). It is typically 1–10 atomic layers thick, about 0.3–3 nanometers. The surface differs fundamentally from the bulk in atomic arrangement, electronic structure and physical and chemical properties. The key service properties of a material surface, such as friction and wear, corrosion, oxidation and biocompatibility, depend mainly on these differences in atomic structure, electronic states and surface energy.

The famous physicist Wolfgang Pauli once said, "God made the bulk; the surface was invented by the devil." This remark by one of the founders of quantum mechanics captures precisely the essential difference between the bulk of a material and its surface. Inside the bulk, atoms are arranged with long-range order: atomic coordination is complete, chemical bonds tend to be saturated, defect levels are low, and composition is uniform and stable. Mechanical properties such as strength, plasticity and toughness are intrinsic properties of the material, following clear rules and highly predictable. By contrast, the surface is where the bulk structure terminates. Crystal periodicity is interrupted; surface atoms are under-coordinated and their chemical bonds unsaturated; the surface is naturally rich in vacancies, steps, kinks, emerging dislocations and other defects; it readily reconstructs and adsorbs foreign impurities; and its composition often differs from that of the interior. As a result, surface properties such as hardness, wear resistance, corrosion resistance, atomic diffusion activity and friction behavior are complex and variable, and highly sensitive to the environment, temperature, friction and wear, corrosive media, plasma bombardment and other conditions.

In most cases, material failure begins at the surface: wear occurs at the surface, corrosion attacks from the surface, and fatigue cracks also initiate at the surface. The surface is the weakest part of a material and the frontier that humans find hardest to control, which is why it has been called "the devil". How to tame this "devil" is a problem humanity has not solved well in a hundred years. The author once wondered whether a protective layer able to resist corrosion, wear and high temperature could be "grown" on the surface of low-grade materials, for example forming stainless steel or nickel-based alloys on ordinary carbon steel. This is not only a scientific question but also a strategic issue for global resource conservation and sustainable development.

Through long years of production practice, people have become increasingly aware of the importance of material surfaces. The surface is as important to a material as skin is to a person. Statistics show that about 30% of the world's energy is consumed by friction and 80% of mechanical parts fail through wear. In 2025, industrial corrosion losses in China amounted to about 3.5% of GDP, and 80% of corrosion failures resulted from inadequate surface protection. Surface science and technology have become key to solving core problems such as the wear and corrosion resistance of machinery, improving energy conversion efficiency, and preventing infection from implanted devices.

Double glow plasma surface metallurgy is an innovation founded precisely on the large difference between bulk and surface. Without changing the composition or structure of the substrate, it fully preserves the substrate's strength and toughness and alloys only the surface. Using the high surface activity created by low-temperature plasma excitation, it overcomes the limits of conventional diffusion-coating processes and achieves controlled diffusion of many metallic elements into the surface, giving the workpiece surface excellent wear resistance, corrosion resistance and resistance to high-temperature oxidation. In this way it effectively tames the devilish surface and turns the "devil's" challenge into an opportunity and an advantage.

## 2 Glow Discharge and Double Glow Discharge Phenomenon

Glow discharge is a very common phenomenon in everyday life. Walk down a city street at night and you will see colorful neon signs everywhere; the light from neon tubes comes from glow discharge.

1. The following are important milestones in the history of glow discharge research:

1) In 1775, the American scientist B. Franklin pioneered the study of atmospheric lightning. Extensive experiments confirmed that lightning in the sky is a kind of electrical discharge.

2) In 1835, the British scientist M. Faraday discovered gas glow discharge in a vacuum tube and observed its layered structure.

Figure 1 shows a glow discharge in a vacuum tube and its luminous layers. From cathode to anode, the regions are: Aston dark space–cathode glow–cathode dark space–negative glow–Faraday dark space–positive column–anode dark space–anode glow. The Aston dark space, cathode glow and cathode dark space together account for the largest part of the voltage drop in a glow discharge and determine whether a glow discharge can occur. The combined width of these three regions is called the cathode fall region, dk, and depends on voltage and gas pressure. The value of dk is very important for every technology that uses glow discharge and for the design of its equipment, including the prevention of arc discharge.

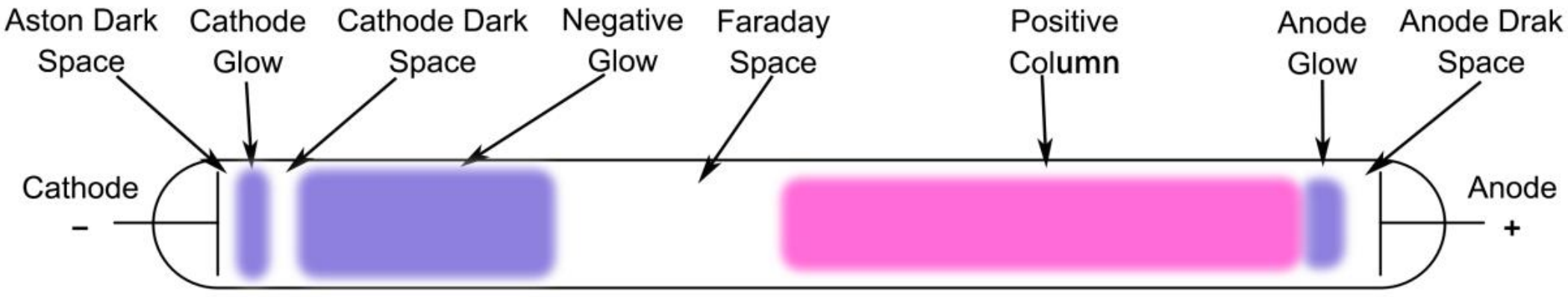

Figure 1 Luminous distribution and layering of a glow discharge

3) In 1879, the British scientist W. Crookes studied the properties of gas discharges and named the fourth state of matter "plasma".

4) In 1928, the American scientist I. Langmuir found that in the positive column of a discharge the densities of electrons and positive ions are roughly equal, so that the whole is electrically neutral. He formally named this state of matter in the positive column plasma.

2. The plasma produced by glow discharge is the fourth state of matter after solid, liquid and gas. Driven by the electric field, the positive ions produced by glow discharge (of non-metallic elements such as argon and nitrogen, as well as of metallic elements) bombard the cathode surface and produce the following effects:

1) Cleaning effect: ions bombarding the cathode remove oil contamination from

the workpiece surface and decompose surface oxides.

2) Sputtering effect: any material at a negative potential in the vacuum chamber will have elements sputtered out of it under positive-ion bombardment.

3) Heating effect: ion bombardment of the cathode releases energy and can heat the workpiece to above 800 °C.

4) Defect generation: ion bombardment can create a defect layer with large numbers of vacancies and dislocations at the cathode surface.

5) Diffusion effect: ion bombardment heats the workpiece to the temperature required for diffusion, so alloying elements diffuse into the workpiece, to depths of more than 500 micrometers.

6) Accelerated chemical reactions: glow discharge can greatly increase chemical reaction rates and lower reaction temperatures.

3. In 1930, the German scientist B. Berghaus was the first to use glow discharge to invent ion nitriding, regarded as one of the most important achievements in surface engineering. Ion carburizing, ion sulfurizing and ion carbonitriding were later developed. For nearly a century, people tried to break the limitation that ion nitriding could be applied only to non-metallic elements, but without success.

In 1972, the author began research on ion nitriding. Building on years of work on ion nitriding, the author developed "titanium ion nitriding" to further increase nitriding speed, and the "titanium–nitrogen–carbon ternary ion co-diffusion technology" to raise the surface hardness of steel, which won China's National Technological Invention Award.

To break the limitation that ion nitriding could be applied only to gaseous non-metals, the author, over years of experimental work on ion nitriding, kept thinking about how glow discharge could be applied to most solid alloying elements to achieve surface alloying of steels. After long reflection, the author came to realize that the key problem was how to vaporize and evaporate solid alloying elements so that they could enter the glow discharge atmosphere as atoms.

During ion nitriding experiments and observations, the author noticed the following two phenomena:

1) under ion bombardment, micro-arc discharges on the workpiece surface and "golden sparks" produced by sputtering;

2) a steadily growing amount of iron powder, surprisingly, on the base plate of the vacuum chamber.

Linking these two phenomena gave the author great inspiration. The author realized that the iron powder deposited on the base plate must be solid iron that had been sputtered off by ion bombardment and then settled. The author therefore had the following idea: why not add a negatively charged "source electrode" between the anode and the cathode of the ion nitriding equipment? The source would be made of the alloying element to be diffused and held at a negative potential, as the workpiece is. Separate DC power supplies would be connected between the anode and the cathode and between the anode and the source. Under glow discharge, ions would bombard the source, sputtering out its alloying elements, which would then enter the glow discharge atmosphere. The workpiece would be heated to a set temperature by ion bombardment, and the alloying elements deposited on its surface would diffuse thermally into it to form a surface alloy layer.

In 1978, based on this idea, the author modified ion nitriding equipment and observed in experiments that separate glows formed around the workpiece and around the source, thereby discovering the "double glow discharge phenomenon". After in-depth study of the characteristics of double glow discharge, the author invented "double glow plasma surface metallurgy technology" in 1980.

## 3 Double Glow Plasma Surface Metallurgy Technology (Xu-Tec Process)

### 1. Basic principle

Double glow plasma surface metallurgy is a surface alloying technology. Using the double glow discharge phenomenon under low vacuum, it forms alloy layers with excellent physical and chemical properties on material surfaces through ion bombardment, sputtering, transport through space, deposition and diffusion, and chemical reactions between alloying elements and substrate elements.

The basic principle of the Xu-Tec Process is shown in Figure 2. A vacuum vessel contains three electrodes: the anode, the workpiece cathode, and the source made of the alloying element. Two DC power supplies with adjustable voltage (0–1200 V) are connected, one between the anode and the workpiece and one between the anode and the source. Both the workpiece and the source are at negative potential. After the vacuum chamber is evacuated, a certain amount of argon is introduced to reach a set pressure, and the two DC power supplies are switched on. As the supply voltages rise, glow discharges appear simultaneously between the anode and the workpiece and between the anode and the source; this is the so-called "double glow discharge phenomenon". The Xu-Tec Process uses this phenomenon to perform two different functions. In one glow discharge, argon ions bombard the source, sputtering alloying elements from its surface; these travel through space and are adsorbed on the workpiece surface. At the same time, argon ions from the other glow discharge bombard the workpiece and heat it to a high temperature (e.g., 800–1000 °C), so that the sputtered alloying elements diffuse thermally into the workpiece and then react chemically with the substrate elements to form a surface alloy layer.

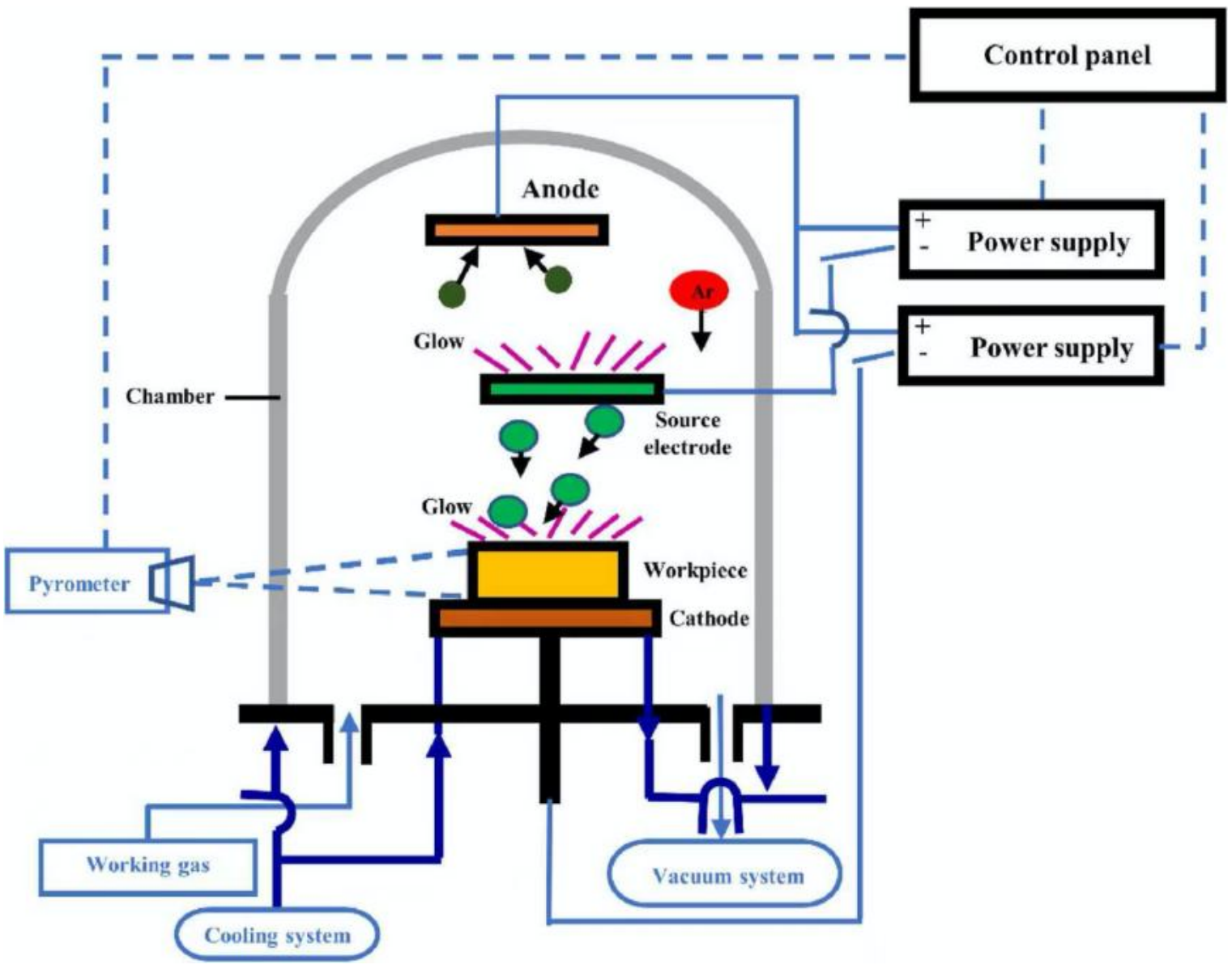

Figure 2 Schematic diagram of principle of double glow plasma surface metallurgy

2. Potential configuration of the cathode (workpiece) and source

Initially, to allow directed motion of positive alloying-element ions, the workpiece potential was set more negative than the source potential. However, because the degree of ionization under glow discharge is very low, most of the sputtered alloying elements are neutral atoms. We therefore changed the configuration so that the source potential was more negative than the workpiece potential. This greatly increases the intensity of ion bombardment and sputtering of the source, raises the supply of alloying elements, and increases their concentration in the surface alloy.

Experiments have shown that a surface alloy layer forms on the workpiece whatever the configuration of workpiece and source potentials. But when the source potential is more negative than the workpiece potential, surface alloys with a higher content of alloying elements are obtained.

3. Double glow discharge modes:

Double glow plasma surface metallurgy has the following discharge modes:

1) Independent discharge mode: when the distance between workpiece and source is greater than twice the cathode fall region (2dk), the glows of the workpiece and source do not overlap. The main feature is that the discharge parameters of the workpiece and the source are independent and do not interfere with each other. This was the main discharge mode used in the early stage of research.

2) Unequal-potential hollow cathode discharge mode: to intensify the glow discharge, increase the supply of alloying elements and raise their content in the surface alloy, the author brought in the conventional hollow cathode glow discharge phenomenon and developed the unequal-potential hollow cathode discharge mode. Unequal-potential hollow cathode discharge occurs when the workpiece–source distance is less than 2dk: the two cathode fall regions overlap and the discharge current multiplies. Its main feature is that the discharge parameters of workpiece and source affect each other and cannot vary fully independently; when either the workpiece voltage or the source voltage rises or falls, the currents of both cathodes rise or fall with it. Because the workpiece and source are at different negative potentials, this is called the unequal-potential hollow cathode discharge mode. It is now the main discharge mode of double glow plasma surface alloying.

3) Pulsed discharge mode. In the 1990s, to prevent arc discharge, researchers around the world began using pulsed DC power supplies, which led to the pulsed discharge mode. Pulsed power is mainly applied to the workpiece but can also be applied to both workpiece and source. The pulsed mode very effectively suppresses arcing and improves process stability and surface alloy quality. Today it is the most widely used discharge mode.

4. Main process parameters and influencing factors:

Double glow plasma surface metallurgy involves many process parameters and influencing factors, such as argon pressure, cathode voltage, source voltage, cathode current, source current, workpiece–source distance, treatment temperature, holding time, argon purity and flow rate, the shapes and relative positions of workpiece and source, the frequency and duty cycle of the pulsed power supply, and the uniformity of argon pressure and temperature distribution in the vacuum chamber.

Through extensive optimization experiments, the typical main process parameters are as follows:

Argon pressure: 15–50 Pa;

Source voltage: 800–1200 V;

Workpiece voltage: 300–600 V;

Workpiece–source distance: 10–30 mm;

Alloying temperature: 800–1200 °C;

Holding time: 1–10 h.

Extensive experience shows that, when treating workpieces with the Xu-Tec Process, if a deposited layer of alloying elements forms on the workpiece surface first, that layer becomes a barrier to further diffusion of the alloying elements into the workpiece. To avoid this, at the start of surface alloying, after cleaning the workpiece and source surfaces by glow discharge, the argon pressure can be raised directly to the working pressure and the workpiece and source power supplies switched on to heat the workpiece. The supply voltages are adjusted continuously to bring the workpiece gradually to the target high temperature. Only then is the source voltage made much more negative than the workpiece voltage, to intensify sputtering of the source and supply alloying elements, which diffuse into the workpiece to form a gradient surface alloy layer.

Conventional plasma nitriding has long been confined to a single glow discharge system. The core breakthrough of the Xu-Tec Process is a coupled glow discharge between two cathodes: the source material (almost any solid metallic element in the periodic table, or a combination of elements) is sputtered by ion bombardment into the glow discharge space, transported by the plasma and adsorbed on the workpiece surface. Driven by the concentration gradient and a non-equilibrium vacancy gradient, the alloying elements diffuse into the substrate. Chemical reactions between alloying and substrate elements form a gradient alloy layer, containing solid solutions and intermediate phases, from the surface inward. This surface alloy layer is metallurgically bonded to the substrate, with none of the physical interface found in conventional coatings.

Double glow plasma surface metallurgy has moved plasma materials chemistry from "restriction to a few elements" into a new era of "free metallurgical design with a broad spectrum of elements from the periodic table".

The contributions of Xu-Tec technology lie in three areas:

1) A breakthrough in research conditions. The Xu-Tec Process needs neither extremely low temperatures nor ultra-high vacuum; surface alloying is achieved at argon pressures of tens of pascals and temperatures from several hundred to about a thousand degrees Celsius. This allows atomic diffusion, interfacial phase transformation, and the formation of solid solutions and intermediate phases to be studied and applied systematically under ordinary working conditions close to industrial practice.

2) Innovation in theory. Around Xu-Tec technology, the author and his team established a non-equilibrium diffusion theory centered on "vacancy formation by ion bombardment and vacancy-gradient diffusion" and built a "double glow coupling" model of plasma–solid surface interaction. They showed that glow discharge low-temperature plasma has complex dynamic characteristics, including strong nonlinearity, non-equilibrium, multi-field coupling and spatiotemporal self-organization, and characterized it as a microscale chaotic system that can be studied quantitatively. This theoretical system deeply integrates plasma physics, surface chemistry and materials thermodynamics and provides a new theoretical framework for surface science under non-extreme conditions.

3) Integration of science and engineering. Xu-Tec technology is the first to bring the microscopic mechanisms of atomic behavior on solid surfaces and the evolution of interfacial structure systematically into macroscopic metallurgical processes, creating a complete chain from material microstructure to engineering service performance. This link fills an academic gap where basic research struggled to connect with engineering applications, and establishes an entirely new research paradigm.

Around 1985, double glow plasma surface metallurgy (the Xu-Tec Process) was granted patents in the United States, the United Kingdom, Canada, Australia, Sweden and other countries [1-6]. In 1989 it received support from the US "Energy-Related Inventions Program" and the "Small Business Innovation Research Program". In 1992 it won China's National Technological Invention Award, and in 1994 it was selected by the State Science and Technology Commission as a "major key technology" of the 863 High-Tech Program.

The concept of "plasma surface metallurgy" was put forward by the author in 1982 at the "10th International Symposium on Discharges and Electrical Insulation in Vacuum" held in Columbia, the capital of South Carolina, USA [7].

Today, double glow plasma surface metallurgy is also known by the abbreviations Xu-Tec Process, DGPSM and DG-PSM, and as double cathode glow discharge.

Plasma Surface Metallurgy [8], published by China Science Press in 2008, was the first Chinese-language monograph in the field. In 2017, Springer published the English monograph Plasma Surface Metallurgy: With Double Glow Discharge Technology — Xu-Tec Process [9], which is distributed worldwide.

## 4 Experimental Results: Forming High-Quality Surface Alloys on Low-Grade Materials

In its very first experiment, double glow plasma surface metallurgy successfully diffused tungsten, the element with the highest melting point and one of the heaviest in the periodic table, into the surface of low-carbon steel. This indicated that, in principle, the technology could use any solid metallic element in the periodic table for surface alloying.

To improve the surface hardness, wear resistance, corrosion resistance and high-temperature oxidation resistance of various materials, the following surface alloys have been successfully produced with Xu-Tec technology:

1. Surface alloys formed on carbon steel:

Single-element surface alloys: tungsten, molybdenum, nickel, chromium, aluminum, titanium, niobium, zirconium, tantalum, platinum, cobalt, gold, etc.

Multi-element surface alloys: W-Mo, Ni-Cr, Cr-Nb, Al-Cr, W-Mo-Ti, Co-W-Mo, Al-Cr-Nb, Ni-Cr-Mo-Nb, Ni-Cr-Mo-Cu, etc.

In addition, various types of high-speed steel, stainless steel, nickel-based alloys and super-alloys can be formed. Diffusing copper or silver into the surface of stainless steel produces antibacterial stainless steel. The thickness of surface alloy can be more than 500 μm.

The following example illustrates the characteristics of gradient surface alloys:

Using Inconel 625 alloy as the sputtering target (source), industrial pure iron was plasma surface alloyed at 1000 °C with a holding time of 3 hours. Figure 3 shows the micro-structure of the surface alloy layer and the distribution curves of Ni, Cr, Mo and Nb. The alloy layer is more than 40 micrometers thick; the contents of Ni, Cr, Mo and Nb are distributed in a gradient from the surface, and the microstructure contains solid solution, NbC and Laves phase.

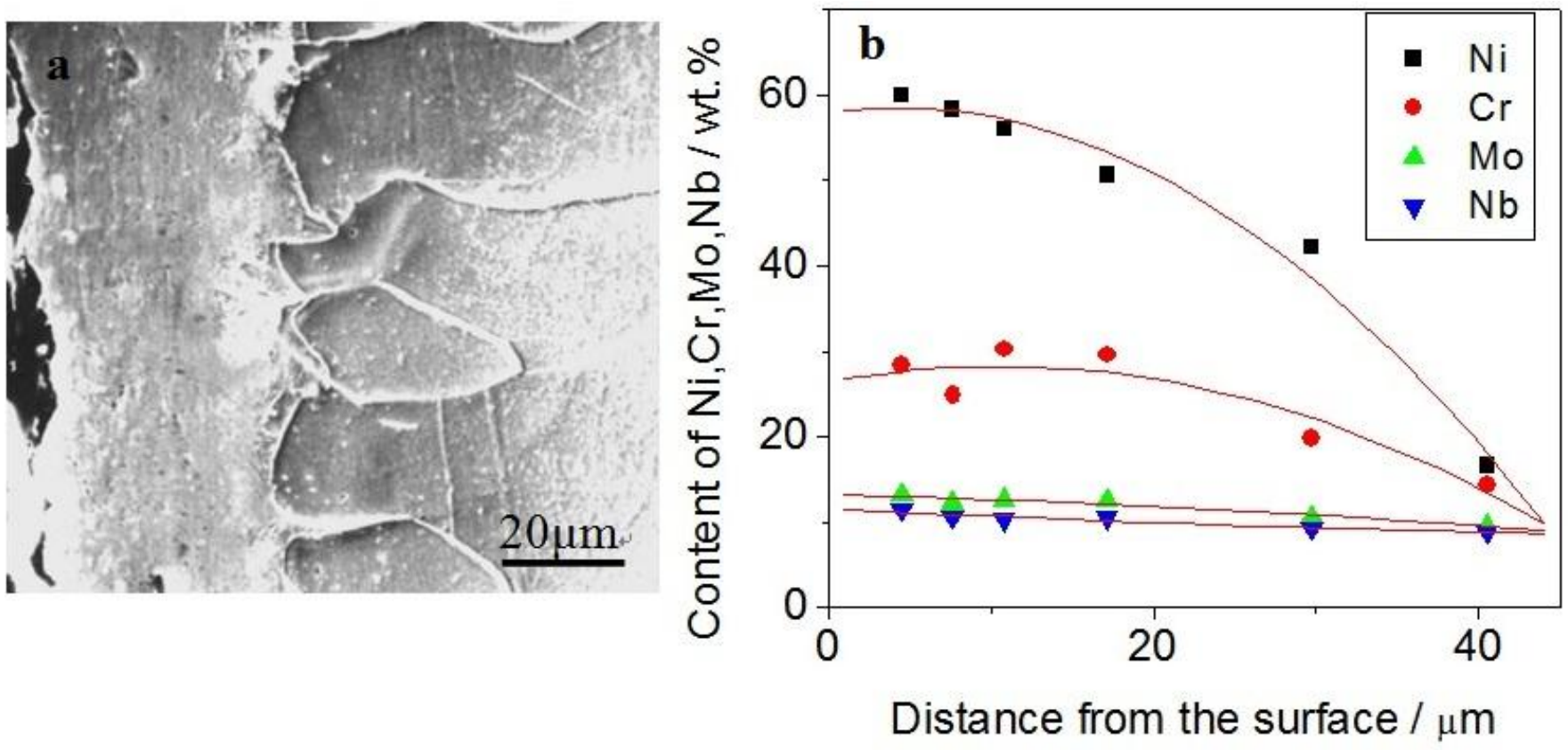

Figure 3 (a) Microstructure of the surface alloy layer and (b) gradient distribution curves of Ni, Cr, Mo and Nb

This example illustrates two features of Xu-Tec technology: the alloying elements enter the metal substrate by thermal diffusion to form a surface alloy, and the alloying elements in the surface alloy are distributed in a gradient.

**2.** Surface alloys formed on titanium and titanium alloys

Single-element alloys: Mo, Cr, Zr, Nb, Ta, Pt, Pd

Multi-element alloys: Cr-Ni, Ti-Mo, Al-Y, Al-Cr, Mo-N, Zr-Er, Zr-Y, Cr-Co-Ni-Al-Ti-Y

**3.** Surface alloys formed on intermetallic compounds

Single-element alloys: Nb, W, Mo, Cr, Ta

Multi-element alloys: Ni-Cr, Cr-W, Cr-Mo, Cr-Nb, Zr-Y, Cr/CrC, etc.

**4.** Surface alloys formed on other metallic materials

Ti, Ni and Ta alloys on copper and copper alloys;

Ni-Co-Cr-Al-Y alloy on Inconel 718;

Ir, Mo and Fe-Cr-Mo-Si alloys on niobium alloys;

Ir, Nb and Ir-Zr alloys on Mo;

Ta and W-Ta-V-Cr alloys on W;

$CuZr_2$ alloy on Zr;

CrSi alloy on Ta.

Extensive experimental results have shown that countless surface alloys with excellent physical and chemical properties can be formed on steels, titanium and titanium alloys, copper and copper alloys, intermetallic compounds and other materials.

The chemical reactions and phase transformations between alloying and substrate elements are very complex and varied. For example, when palladium (Pd) is diffused into pure titanium (Ti), the 50-micrometer alloy layer consists, from the surface inward, of Pd, $TiPd_2$, $TiPd_3$, $Ti_2Pd$, Ti-Pd solid solution, and Ti. In another example, the microstructure of a Cr-Mo surface alloy on Q235 steel contains Fe, $Cr_{23}C_6$, $Cr_7C_3$, $Mo_2C$, $M_6C$ and other metal compounds.

**5.** Ceramizing metal surfaces and metallizing ceramic surfaces

Ceramizing metal surfaces: e.g., forming TiN, WC, TiC and Ti(CN) on carbon steel;

forming TiN, ZrC, ZrCN, TiSiN, etc. on titanium alloys, with good metal–ceramic bonding;

Metallizing ceramic surfaces: e.g., Ti, Zr, W and other metal layers on TiSi30 and $SiN_4$ ceramics;

Mo, W, Ta and Fe-Al-Cr alloys on C/C composites; Ir alloy on WC.

**6.** Ta, W, Mo, Ti, Ni and Cu alloys can be formed on diamond surfaces;

enabling diamond to be joined to metal.

7. Forming diamond on cemented carbide:

After W, Mo, Ta or similar alloy layers are formed on WC-Co cemented carbide, a diamond coating is deposited by microwave CVD. The bond strength between the diamond and the substrate is sufficient for making cutting tools. This technology has been granted an invention patent (CN104746030A).

**8.** In the past five years, Xu-Tec technology has successfully formed functional layers on metal and semiconductor surfaces:

for example graphene oxide films, nanocrystalline Nb layers, W/Ta multilayers, $SiC/Ta_xC$ bilayer coatings and Ta alloy layers.

Using graphene oxide as the sputtering target, Xu-Tec technology can directly form well-adhering graphene films on a variety of substrates, which may be a promising way to produce large-area graphene.

A nanocrystalline Nb layer prepared on a single-crystal sapphire substrate is 600–700 nm thick with a (110) texture. The wear rate of a W/Ta multilayer coating at 500 °C is only 1/65 that of the substrate. A $SiC/Ta_xC$ bilayer coating reduces the corrosion current density of stainless steel to 37.6% of its original value.

The entire Xu-Tec process, including vacuum, glow discharge, ion-bombardment sputtering, deposition, diffusion and the chemical reactions of alloying elements within the substrate, involves no corrosion or pollution whatsoever. Moreover, the surface alloy layer is only about 0.1–1% as thick as the workpiece, so very little alloying element is consumed: about 1% of the whole workpiece, or even less. Xu-Tec is a textbook example of an environmentally friendly, resource-saving technology.

In summary, extensive experimental results show that double glow plasma surface metallurgy is a very powerful surface alloying technology that can turn low-grade materials into high-grade ones and has very broad prospects for industrial application.

In 2022, AIP Advances, a journal of the American Institute of Physics, published a review titled "A Modern-day Alchemy: Double Glow Plasma Surface Metallurgy Technology", setting out the principle and applications of the technology systematically [10][15].

## 5 Industrial Application Examples and Prospects

In 1984, the author's team began applied research on industrial products such as steel plates and sawing tools. Targeting the bimetal high-speed-steel saw blade invented in the United States, the team used the Xu-Tec Process to diffuse tungsten and molybdenum into the teeth of saw blades made of low-carbon steel; after carburizing and quenching, the teeth became high-speed steel. The result was the "double glow plasma surface metallurgy high-speed-steel saw blade". The blade is flexible and does not break, and its cutting performance fully meets the US standard for bimetal high-speed-steel saw blades. In addition, a colloid mill measuring 450 mm in diameter × 300 mm was given W-Mo alloying followed by carburizing and quenching to form high-speed steel, increasing its service life fivefold.

Some experts regard plasma surface metallurgy high-speed steel as a third generation of high-speed steel, after conventionally melted and powder-metallurgy high-speed steels. Its carbides are extremely fine and dispersed, and its cutting performance is outstanding.

The following three industrial examples illustrate the strategic value of this technology:

**1.** "Double glow plasma surface metallurgy Ni-Cr alloy corrosion-resistant steel plate"[11][12].

In 1985, the author chose steel plate as the first industrial application target of double glow plasma surface metallurgy. In 1986, the team designed and built a large industrial unit able to treat low-carbon steel plates 1 meter long and 0.5 meter wide. The unit could produce 10,000 plasma surface metallurgy high-speed-steel hand saw blades. The successful development of this industrial double glow plasma surface metallurgy furnace marked the technology's move from the laboratory to the factory floor. Preventing arc discharge was the key to the design, because once an arc occurs it can melt the workpiece and even destroy the entire unit.

Professor Li Hengde, a renowned Chinese materials scientist and former president of the International Union of Materials Research Societies (IUMRS), once said, "Forming stainless steel on the surface of ordinary carbon steel has long been a dream of the world's iron and steel industry." Then, in 1987, using Ni80Cr20 as the source material and the Xu-Tec Process, the author's team successfully formed a Ni-Cr surface alloy on low-carbon steel plates measuring 1 m × 0.5 m, producing corrosion-resistant steel plate. Corrosion tests showed that the Ni-Cr alloyed plate was more corrosion-resistant than 316L stainless steel.

Figure 4 shows steel plates and flanges after Ni-Cr surface alloying.

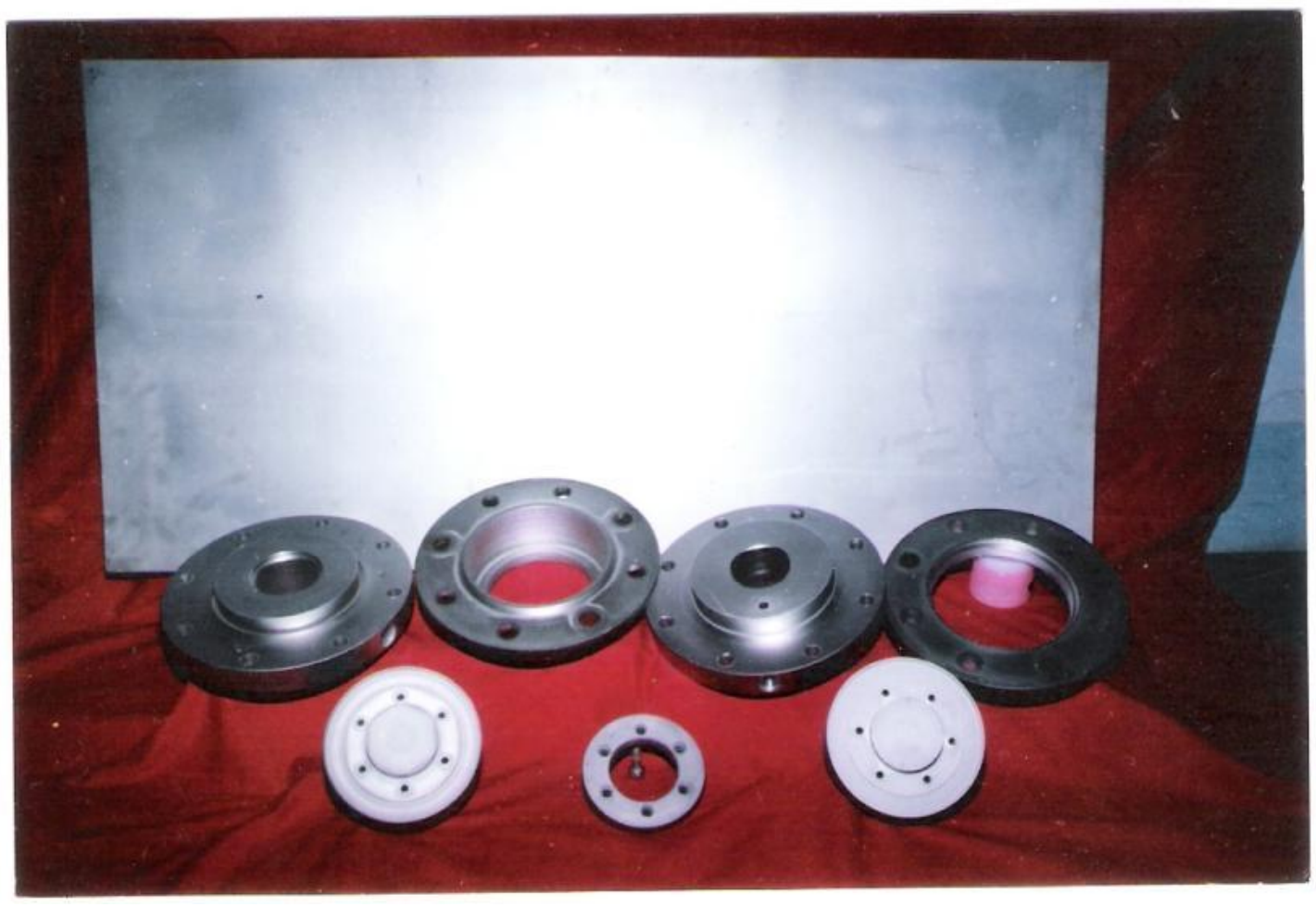

Figure 4 Corrosion-resistant steel plates and flanges with Ni–Cr surface alloy

In 2023, global stainless steel production was 58.44 million tonnes, 85% of it as plate and sheet. If Xu-Tec Ni-Cr alloyed carbon steel plate replaced 20% of this (in practice the figure could be as high as about 50%), 1.94 million tonnes of nickel and 2.33 million tonnes of chromium could be saved each year, worth as much as US$90–100 billion a year.

Over more than two centuries of industrial development, humanity has consumed huge quantities of steel and many other metallic elements, steadily depleting the Earth's metal resources. For example, global steel production in 2023 was 1.8882 billion tonnes, while about 472 million tonnes of steel are lost to corrosion each year, 25% of total output. Global economic losses from metal corrosion in 2025 are estimated at about US$4.5 trillion, equivalent to US$856,000 per minute. This is more than six times the combined losses from natural disasters such as earthquakes, floods and typhoons.

Today, the corrosion and depletion of metals have become a very urgent crisis for humanity, and Xu-Tec technology offers a new way to ease the depletion of the world's metal resources.

**2.** Core components for refining material X

Core components used by the Tianjin Research Institute of Physical and Chemical Engineering to refine material X suffered severe corrosion and short service life, a problem that had troubled the institute for more than 30 years. Professor Zhang Pingze of the author's team used Xu-Tec technology to form a tantalum alloy on the surface of these components, which not only solved the problem but also extended their service life more than twentyfold. This result can save the institute more than 10 billion yuan a year.

**3.** High-silicon steel with 6.5% silicon (Fe-6.5%Si)

High-silicon steel containing 6.5% silicon has outstanding magnetic properties, but producing it on a large scale is a major challenge worldwide. Over the past 30-plus years, China's five largest steel companies, among others, have invested more than 10 billion yuan in high-silicon steel research without success. With the support of a young entrepreneur, the author's team used Xu-Tec technology in the laboratory to produce high-silicon steel containing 6.5% silicon. The process is simple and easy to carry out and causes no corrosion or pollution. However, owing to a poor economic climate, the investor ran into funding difficulties and the research had to stop. Experts estimate the market value of high-silicon steel at about 100–150 billion yuan.

In 2026, the author's team published a paper on high-silicon steel in an academic journal, reporting the successful preparation of Fe-6.5wt%Si high-silicon steel by the Xu-Tec Process [14].

According to gas discharge theory and the characteristics of glow discharge, the glow expands as the area of the workpiece (cathode) increases, and the source can also be enlarged as the workpiece area grows. When large steel plates were treated, the surface area was 0.5 square meters. In mass production of hand saw blades, one furnace load could hold 10,000 blades, with a total surface area of 3 square meters. Non-uniformity appeared at the edges of these workpieces. How to form uniform alloy layers over large areas is an important issue that cannot be ignored on the road to industrialization. The uniformity of large-area plasma surface metallurgy involves complex factors such as the distributions of gas pressure, glow intensity and treatment temperature. In addition, workpiece shape, source structure, external heat sources, insulation structure, and the edge structures of workpiece and source must all be considered in designing and building large plasma surface metallurgy equipment. When treating large steel plates, providing some relative motion between the steel plate and the source plate is an important way to improve the uniformity of the surface alloy.

The technology has very important application prospects in machinery manufacturing, energy, transportation, medicine, shipbuilding and marine engineering, aerospace and the nuclear industry, for example:

Aerospace: high-temperature oxidation resistance of engine blades, fatigue resistance of landing gear, etc.

Biomedicine: antibacterial and biocompatible alloy layers for implants and medical devices [16].

Marine engineering: seawater-corrosion-resistant alloys for ships, drilling platforms, etc., greatly extending service life.

Nuclear industry: tungsten-based surface alloys for plasma-facing materials in fusion devices; $Cr_xN$ coatings for fuel cladding (Zr alloys), etc.

These examples show that Xu-Tec can not only greatly improve the quality and service life of industrial products but also produce thin-film and composite materials with special properties.

## 6 Diffusion Mechanism under Glow Discharge and Low-Temperature Plasma

Double glow plasma surface metallurgy has gone through a long series of developments and improvements: the design and construction of laboratory test equipment; the configuration of the negative potentials of the workpiece cathode and source cathode; the design and improvement of power feedthroughs for the workpiece and source; the design of source composition and shape; optimization of many process parameters; the chemical reactions between alloying and substrate elements; analysis of the composition and microstructure of gradient surface alloys; measurement of the physical and chemical properties of surface alloys; the design and construction of industrial production equipment and a demonstration production line; and the use of pulsed DC power supplies and computer control.

1. Diffusion mechanism under ion bombardment

Practice has shown that ion nitriding is much faster than gas nitriding: to obtain the same nitrided case depth, ion nitriding needs only 1/3 to 1/5 of the holding time of gas nitriding. Five or six hypotheses were proposed at the time to explain this, but none of them was linked to the characteristics of glow discharge. The author, however, held that the defining features of ion nitriding are glow discharge and ion bombardment, so its mechanism must be linked to ion bombardment. In 1979, the author was the first to propose a diffusion mechanism based on surface defects and vacancies created in the workpiece under ion bombardment. In 1987, he went further and proposed a diffusion mechanism based on the vacancies and vacancy gradients formed under ion bombardment, a major breakthrough relative to classical diffusion theory. Classical diffusion theory rests on thermodynamic equilibrium: the driving force of diffusion is the concentration gradient, and the diffusion coefficient is determined by temperature and the intrinsic properties of the material. In the Xu-Tec Process, by contrast, the driving force comes mainly from the non-equilibrium vacancy concentration produced in the surface layer by ion bombardment, together with the concentration gradient of the alloying elements. These vacancies exist in the surface layer at densities far above thermal equilibrium and can dissolve more of the diffusing elements, increasing the concentration difference and the diffusion rate. In addition, surface vacancies diffuse into the substrate, forming a vacancy concentration gradient that becomes a fast path for the diffusion of alloying elements. This non-equilibrium diffusion mechanism not only explains the large increase in diffusion rate but also allows diffusion to decouple from the concentration gradient, going beyond the limits of validity of Fick's classical laws of diffusion. Today, this vacancy diffusion mechanism under ion bombardment is widely accepted, but it remains a hypothesis that needs further experimental confirmation.

2. Low-temperature plasma produced by double glow discharge

Low-temperature plasma is itself a complex open system: non-equilibrium, multi-field coupled, nonlinear in space and time, with dynamically evolving interfaces. It lacks a mature analytical theory and precise in-situ characterization methods; its predictive theory is incomplete, and the discipline as a whole is still at an early stage. The core academic contribution of Xu-Tec technology is to have built a systematic, innovative theory in this immature frontier field. Through the coupled double glow discharge mechanism, it established a non-equilibrium diffusion theory driven by the vacancies and vacancy gradients created by ion bombardment, and built an entirely new theoretical framework for the cooperative diffusion of multiple elements at the plasma–solid interface and their chemical reactions and phase transformations with substrate elements. It established a research paradigm for materials surface chemistry distinct from conventional melting, film-coating and diffusion-coating technologies. This theory breaks down the barriers between plasma physics, surface physics and chemistry, and metallurgical engineering, and provides a new theoretical foundation and technical platform for research on non-equilibrium surface metallurgy under multi-field coupling.

The discovery and control of chaotic behavior in low-temperature plasma is the most profound part of the physical basis of the Xu-Tec Process. The author points out that glow discharge low-temperature plasma is a typical nonlinear dissipative system, with complex dynamic features: a nonlinear current–voltage characteristic; closed positive and negative feedback loops coupling many physical processes; spatiotemporal self-organization and instability (striations, layering, periodic/chaotic oscillation); multiscale nonlinear superposition (microscopic collisions, mesoscopic transport, macroscopic circuit coupling); and memory effects and hysteresis. Because Xu-Tec involves so many parameters and influencing factors, the nonlinearity of glow discharge plasma together with double glow coupling allows it to be regarded as a "tiny chaotic system". This characterization not only explains the physical origin of the process's high sensitivity to its parameters but also gives theoretical guidance for stable control of the glow discharge, in particular for suppressing the transition from glow to destructive arc discharge.

Centered on the double glow discharge phenomenon, the author systematically studied the coupling between the two glow regions, material transport, and coordinated control mechanisms. When the workpiece–source distance exceeds twice the width of the cathode fall region 2dk, the double glow is in the independent discharge mode and the two power supplies can be controlled independently; when the distance is less than 2dk, it enters the "unequal-potential hollow cathode discharge" mode. Superposition of the two glows produces strong nonlinear coupling, a sharp rise in current density, and highly complex plasma behavior. This theory provides a physical basis for optimizing double glow process parameters and reveals the physical character of glow discharge plasma as a nonlinear complex system.

In the history of world science, most major technological breakthroughs have followed a "division of labor" model: basic discoveries are made by academia, technical inventions by R&D institutions, and industrialization is driven by companies. The blue LED is a typical example: from the concept of electroluminescence proposed in 1935, to the invention of the red LED in 1962, to Shuji Nakamura's 1993 breakthrough in gallium nitride crystal growth that produced the blue LED, the journey took nearly 60 years and was completed by several teams in relay.

The Xu-Tec Process, however, followed an entirely different, "One Continuous Thread" " path. From posing the scientific question in 1976, to discovering the double glow discharge phenomenon in 1978 and inventing the Xu-Tec Process in 1980; through establishing the non-equilibrium diffusion theory and building the double glow coupling model, optimizing the process, developing industrial furnaces and setting up a demonstration production line; to a series of research results on steels, titanium alloys, copper alloys and intermetallic compounds, and industrial applications in steel plates, saw blades, colloid mills and equipment for refining material X — every step of this complete innovation chain, spanning more than forty years, was carried out by research teams led independently by the author himself.

## 7 Objective Testing and Evaluation

During nearly half a century of development, double glow plasma surface metallurgy received strong attention from China's Ministry of Science and Technology and the 863 High-Tech Program, won the National Technological Invention Award, and was selected as one of the 15 "major key technologies" of the 863 Program. It also received funding for two research projects supported by the US government. However, for many complex reasons, research on the technology long remained confined to the Institute of Surface Engineering at Taiyuan University of Technology, which the author founded in 1984. That institute no longer exists. Even so, because the author firmly believes in the importance of this technology, he and the students he trained have persisted in its research and development under very difficult conditions. The author is very grateful to senior Chinese materials scientists and to well-known companies, research institutions and scientists in Europe and the United States for their attention to and support of double glow plasma surface metallurgy.

1. Krupp Stahl AG, Germany

In early 1987, Krupp Stahl AG invited the author to lecture at the company. The author brought two carbon steel plate samples treated by the Xu-Tec Process to Krupp for testing. The company's metallographic examination showed a surface alloy layer 16–80 μm thick; energy-dispersive X-ray microanalysis (RMA) showed the surface alloy to be nickel-based: 57%–65% nickel, 19%–21% chromium and 16%–21% iron. The test report stated explicitly: "This is a NiCrFe alloy with high corrosion resistance." A 10 μm martensitic alloy transition layer between the substrate and the surface was direct evidence of metallurgical bonding. Krupp named this technology from China "Xuloy", a combination of "Xu" and "alloy". Naming a foreign technology after its inventor's surname is the highest tribute the international industrial community can pay an inventor.

2. Lecture and on-site experiment at Southwest Research Institute (SwRI), USA:

From 15 to 17 February 2006, Southwest Research Institute invited the author to give a lecture. Afterwards, using the institute's ion nitriding equipment, the author carried out a chromium alloying experiment on low-carbon steel using a double glow equal-potential method. Process parameters and test results: treatment time 2 hours; treatment temperature about 900–1000 °C. SwRI senior scientist Dr. Ronghua Wei examined the samples: surface alloy layer thickness 50 μm; surface Cr concentration 20 at%, decreasing gradually from the surface inward to about 5 at% at 50 μm.

The conclusion of the test report was: "Your technique is indeed a new method for diffusing metallic elements into metals or ceramics. I believe this technology will have wide applications in industry."

3. Dual funding from the US Department of Energy and Department of Defense (1989–1992)

Amid fierce competition, the Xu-Tec Process won research funding from the US Department of Energy (DOE) "Energy-Related Inventions" program (contract no. DE-FG01-92CE15503) and from the US Department of Defense (DOD) "Small Business Innovation Research" program (award no. F08635-90-C-0366). In 1989 the author and his sponsor founded Plaur Inc. and set up a plasma surface metallurgy laboratory at the University City Science Center in Philadelphia. Both research projects were successfully completed in 1992.

4. In January 1981, the Wisconsin Innovation Center in the United States evaluated Xu-Tec against 33 criteria and concluded: " The ' Xuloy Technology' received a SLR of 52 which, relative to the 1600 other inventions we have evaluated since 1980, is quite high. In fact, less then 2 percent of the other invention we have reviewed have received scores of 50 or above."

5. University of Birmingham, UK, obtained an EU "Marie Curie" Sino-British collaborative project (Marie Curie IIF) to develop triple glow plasma equipment using Xu-Tec. The project produced 5 papers and patent applications.

6. Business Week (USA, July 24, 1989) ran a report titled: "A BREAKTHROUGH IN MAKING METAL TOUGHER"

7. Materials and Processing Report (USA, 9 December 1987) commented: "NOVEL SURFACE ALLOYING PROCESS --THE LEADING EDGE TECHNOLOGY WORLDWIDE"

Originals of the above test reports and related documents are kept at the author's home and are available for inspection.

## 8 Other Applications of Double Glow Discharge Phenomenon[13]

The discovery of the double glow discharge phenomenon led to the invention of double glow plasma surface metallurgy. Since then, the author and his students have used the phenomenon to invent the following series of new technologies:

1. Double glow brazing
2. Double glow sintering
3. Paste-assisted glow ion metallizing
4. Arc-assisted glow ion plating and diffusion
5. Multi-arc ion metallizing
6. Double glow nanopowder preparation
7. Double glow diamond film synthesis
8. Double cathode high-frequency glow plasma surface metallurgy
9. Triple cathode plasma surface metallurgy
10. A new method for high-entropy alloy research — the "alloy phase spectrum"

In 2004, Yeh Jien-Wei of Taiwan, China, and Cantor of Oxford, UK, independently published landmark papers almost simultaneously, formally introducing high-entropy alloys (HEAs). The phase diagrams of high-entropy alloys are very complex, which makes experimental research difficult. With long heating and holding times, Xu-Tec technology can form gradient alloy layers more than 1000 micrometers thick whose composition varies continuously from the surface into the substrate. Such a layer can serve as an "alloy phase spectrum" displaying high-entropy alloys of different compositions. Combined with electron-microscopy analysis of local composition, structure and properties, it can efficiently yield phase diagram information for high-entropy alloys, avoiding the tedious and time-consuming traditional methods.

11. Double glow plasma chemistry

In 1967, F. K. McTaggart proposed the concept of plasma chemistry. Applying the double glow discharge phenomenon to plasma chemistry would not only enhance the glow discharge but also supply metallic elements to take part in chemical reactions, potentially giving rise to "double glow plasma chemistry".

The double glow discharge phenomenon is an abnormal glow discharge coupled between two cathodes at unequal potentials under low vacuum. More than ten new technologies have been derived from it, which shows that it is an original new physical phenomenon within gas discharge in the field of low-temperature plasma physics. It not only led to the invention of double glow plasma surface metallurgy but can also drive a cluster of innovations in applied technologies.

More than 60 years of scientific research have taught me that there is still great room for creation and invention in classical physics, because classical physics may still hold many new phenomena not yet known or discovered. Moreover, experiment and observation remain the source of creativity.

For details of the above technologies, see Chapter 13 of the 2017 Springer monograph [9].

## 9 Conclusion and Outlook

For over a century, it has remained an unsolved scientific challenge in surface engineering to effectively utilize solid alloying elements in the periodic table to achieve controllable surface alloying and construct high-performance alloy layers on metallic substrates.

To address this long-standing technical bottleneck, the double glow plasma surface metallurgy technology (Xu-Tec), originally invented by the author in 1980, breaks the traditional limitation that conventional plasma modification is only applicable to non-metallic elements. This technology enables the fabrication of diverse high-performance surface alloys on various metallic substrates using solid alloy sources, thereby establishing the new interdisciplinary field of plasma surface metallurgy.

The material surface acts as the functional skin that dominates service performance. It fundamentally determines the wear, corrosion, fatigue, and high-temperature oxidation behaviors, as well as the overall service life of engineering components. The Xu-Tec process establishes an innovative and revolutionary material manufacturing paradigm: low-cost substrate + precise surface alloying = high-end precious alloy performance. Without sacrificing the toughness and strength of the substrate or consuming massive scarce alloying elements, this technology achieves a dramatic enhancement in surface properties, greatly improving the quality of industrial components and extending the service life of engineering equipment.

Metallic structural materials, especially steels, remain the most fundamental and widely used structural materials in global industry. By virtue of the Xu-Tec technique, high-performance surface layers equivalent to stainless steel, high-speed steel, nickel-based alloys, and super-alloys can be fabricated on ordinary carbon steel substrates, enabling low-cost base materials to acquire premium alloy surface properties. Facing the continuous global consumption and gradual depletion of metallic mineral resources, Xu-Tec significantly saves precious alloying elements and provides an efficient, eco-friendly, and sustainable solution to alleviate global metal resource shortages.

This technology possesses extremely broad application prospects in high-end equipment manufacturing, energy industries, transportation, marine engineering, aerospace, nuclear industry, and national defense. Large-scale industrial promotion and application centered on the Xu-Tec core technology can foster a strategic emerging industrial system featuring green manufacturing, high performance, and resource conservation. It will generate tremendous global economic and social benefits and contribute substantially to the sustainable development of modern industry worldwide.